\documentclass[preprint,12pt,authoryear]{elsarticle}

\usepackage{fontspec}
\usepackage{amssymb}
\usepackage{graphicx}
\usepackage{amsmath}
\usepackage{xurl}
\usepackage[hidelinks,breaklinks=true,hypertexnames=false]{hyperref}
\usepackage{booktabs}
\usepackage{array}
\usepackage{tabularx}
\usepackage{float}
\usepackage[final]{microtype}

\myfooter[L]{Europa Structura - Defense \& Security Research Series}

\begin{document}
\begin{frontmatter}

\title{Mapping Europe's Defence Industrial Dependencies\\[0.5em]
\large What published research establishes about procurement, supply and industrial control}
\author{Europa Structura AISBL}
\address{Defence \& Security Research Series}
\author[inst1]{Mattias Bergstrom}
\affiliation[inst1]{organization={Europa Structura AISBL},city={Brussels},country={Belgium}}
\affiliation[inst2]{organization={Technology Institute},city={Frankfurt},country={Germany}}
\author[inst1,inst2]{Bjoern Holste}
\date{Editorial review draft v0.5 \textbar{} 11 December 2026 \textbar{} Evidence synthesis}

\begin{abstract}
This paper synthesises published research on European defence industrial dependencies. It compares early acquisition estimates, signed production contracts, delivered imports, official expenditure and studies of industrial control. The evidence supports three conclusions. European manufacturers captured most of the value in the International Institute for Strategic Studies’ dataset of selected production contracts signed by European NATO countries from 2022 through 2025. At the same time, the United States supplied most of those countries’ imported major arms by volume in SIPRI’s 2021–2025 series. Finally, defence equipment spending has risen sharply across the EU, while joint procurement remains a minority of that spending. Together, these findings support targeted action on dependencies that limit substitution or long-term control, and demand coordination where national orders can credibly be combined. The review also examines dependencies in digital services, hardware and cross-border communications, where supplier exit, ongoing support and interoperability shape industrial control.
\end{abstract}

\end{frontmatter}

\section{Question, Scope and Method}
Where does published research establish an industrial dependency, and which policy response follows from the evidence? The European Commission and High Representative identify dependencies, limited scale and fragmented demand as policy problems in the European Defence Industrial Strategy and the Readiness 2030 White Paper \citep{european_commission_industrial_strategy_2024,european_commission_white_paper_2025}. This paper tests how far published evidence supports conclusions about those problems.

The paper uses a targeted narrative synthesis of official EU assessments, institutional datasets and independent studies published from 2023 through 11 December 2026. Sources were selected for relevance to the question, traceable quantitative evidence or a documented industrial mechanism. For each quantitative result, the synthesis retains its period, geography, unit, denominator and coverage. It prioritises originating studies and treats policy documents relying on the same estimates as part of the same evidence chain. The search was purposive. The paper does not claim exhaustive coverage of the literature or produce a pooled estimate from incompatible measures.

Four distinctions guide the analysis. Procurement exposure concerns who receives orders. Import exposure concerns recorded deliveries or cross-border flows. Industrial dependency requires evidence of reliance, the consequences of interruption and the feasibility of substitution within a relevant period. A capacity or financing constraint requires separate evidence on how demand, production and access to capital interact. EU-27 and European NATO figures retain the geography of the source.

\section{Procurement and Imports}
\subsection{What the Headline Estimates Measure}
\textit{IRIS, June 2022 to June 2023.} Jean-Pierre Maulny estimated that 78\% of approximately €75 billion in announced EU Member State defence acquisitions in this period was being sourced outside the EU \citep[p.~14]{maulny_impact_war_2023}. The EU industrial strategy cites the IRIS analysis in its account of the early procurement surge \citep{european_commission_industrial_strategy_2024}. Bruegel questioned the coverage and transparency of the estimate, using customs data and selected national records to show the importance of domestic and intra-European sourcing \citep{mejino_lopez_imports_2024}. IISS also noted the omission of domestic sales in the IRIS analysis \citep{schreer_procurement_2024}. Treat the 78\% figure as an estimate for the specified early set of acquisition plans, with coverage limitations.

\textit{IISS, 2022 to end-2025.} In a revised and expanded dataset covering more than US\$358 billion of recorded production contracts signed by European NATO countries, IISS attributed approximately 63\% of contract value to European manufacturers and 25\% to US systems \citep[Fig.~6.1]{iiss_defending_europe_2026}. This includes domestic contracts in the dataset and uses a wider geography and period than IRIS. IISS also reports that the absolute value of contracts for US manufacturers increased from more than US\$38 billion in 2018--2021 to more than US\$90 billion in 2022--2025 \citep{iiss_defending_europe_2026}. The European share and growing US order value can coexist.

\textit{SIPRI, 2021--2025.} The United States supplied 58\% of the volume of major-arms imports received by the 29 European NATO members in SIPRI’s grouping. Their import volume was 143\% higher than in 2016--2020 \citep{sipri_arms_transfers_2026}. SIPRI’s trend-indicator value measures transfer volume. It excludes domestic purchases from the import denominator and is distinct from contract value or expenditure. Orders also precede deliveries, sometimes by years.

\subsection{What Follows from the Comparison}
European manufacturers have a substantial position in recorded new procurement, and the US remains the leading external supplier of delivered major arms to European NATO countries. Neither finding controls for future delivery schedules, components sourced abroad, the ability to maintain or upgrade equipment, or the terms governing access to technology. The studies do not establish a single European dependency percentage.

\textbf{Evidence judgement.} The source-specific findings are well supported within their stated measures. A trend in a common EU-wide foreign procurement share, calculated by comparing IRIS with IISS or SIPRI, is indeterminate. Bruegel’s customs and national data provide a check on sweeping claims about import reliance. Their narrower product coverage and selected national cases also limit generalisation \citep{mejino_lopez_imports_2024}.

\section{Industrial Control Beyond the Prime Contract}
Clingendael and HCSS distinguish the location of a prime contractor from the cross-border structure of its supply chain. They also identify exportability, intellectual property and security of supply as factors that shape control over the life of a capability \citep[sections~6.3 and 8]{stoelinga_catching_up_2026}. Supplier nationality therefore captures one dimension of industrial participation. Substitution, maintenance, upgrades and continuing access to critical inputs require separate assessment.

The upstream problem is visible in civilian-adjacent supply chains. Clingendael and HCSS identify dual-use electronics and critical materials as categories of concern \citep[chapters~3 and 4]{stoelinga_catching_up_2026}. The European Court of Auditors independently describes slow import diversification, barriers to domestic production and weak substitution or recycling in its audit of critical raw materials for the energy transition \citep{eca_critical_raw_materials_2026}. Those findings show why an EU contract can still sit on top of a concentrated upstream market. The audit’s energy-sector scope leaves the defence share of demand and the availability of defence-qualified alternatives unresolved.

Eurostat provides a separate illustration of scope. In 2025, the EU-27 imported €173 billion of high-tech electronics and telecommunications goods from outside the EU, or about 32.4\% of €534.1 billion in extra-EU high-tech imports. The same product group accounted for 18.7\% of EU high-tech sold production, a different denominator \citep{eurostat_high_tech_trade_production_2026,eurostat_high_tech_trade_surplus_2026}. These figures describe broad trade and sold output. They leave defence end use, spare capacity and qualified alternatives unknown.

\textbf{Evidence judgement.} The published literature supports assessing upstream exposure and lifecycle control alongside procurement origin. It does not support a comprehensive ranking of dependencies across firms, countries or industrial inputs. The Commission’s staff analysis documents gaps in EU-wide evidence on production capacity, rates, lead times and supply-chain composition \citep[Annex~1]{european_commission_edip_staff_working_document_2024}.

\subsection{Digital Services and Infrastructure}
\textbf{Digital services.} The Commission’s 2026 impact assessment for its proposed Cloud and AI Development Act identifies EU reliance on non-European providers of cloud and AI computing services \citep{european_commission_cloud_ai_impact_2026}. The Commission’s Data Act guidance separately identifies charges, lengthy procedures and limited interoperability as barriers to switching cloud and other data-processing services \citep{european_commission_data_act_explained}. For a defence institution, the same assessment should cover cloud hosting, collaboration and messaging suites, managed identity, software licences and updates. Hosting location, authority over access and updates, and the ability to move the service are separate questions. The EU-wide evidence establishes exposure and plausible switching barriers, while the actual reliance of a defence institution depends on its contracts and deployment.

\textbf{Hardware and ongoing support.} The European Court of Auditors found that the Chips Act was very unlikely to be sufficient to meet the EU’s target of 20\% of the global microchip value chain by revenue in 2030 \citep{eca_chips_act_2025}. This is a market-wide finding. For institutional procurement, the relevant question is whether servers, accelerators, storage and network equipment remain supportable over their intended life. That requires evidence on alternative or replacement parts, firmware maintenance, support terms and who controls updates. A European reseller or assembly site does not settle those questions. Published semiconductor figures alone cannot establish the defence sector’s dependence on individual components.

\textbf{Cross-border communications.} The EU’s submarine-cable action plan identifies a need for more resilient infrastructure and coordinated response and repair \citep{european_commission_submarine_cables_2025}. NATO’s 2026 communications strategy separately identifies standards, interoperability and national legal or regulatory barriers as factors in cross-border communications \citep{nato_communication_networks_strategy_2026}. These findings concern two distinct conditions: continuity of the communications service, and the ability of authorised institutions in different countries to exchange information. The second requires compatible interfaces, recognised identities and agreed rules for sharing information, even when connectivity is available.

Satellite communications illustrate the distinction between an announced response and verified availability. The EU Agency for the Space Programme describes IRIS² as a programme under deployment, with first launches planned for 2029 \citep{euspa_iris2_2026}. It is evidence of a policy response to connectivity dependence. Evidence of substitution requires a service in use by the relevant institutions with continuity and interoperability demonstrated.

\textbf{Evidence judgement.} The published sources justify treating digital services, hardware support and communications as industrial dependencies alongside physical procurement. The policy test is whether an institution can continue operating, change provider and cooperate across borders under the relevant technical and legal conditions. Aggregate market shares and programme announcements cannot determine that for a specific institution. RP-003 develops the corresponding institutional-control tests for administrative AI \citep{europa_structura_sovereign_ai_defence_2026}.

\section{Industrial Scale, Cooperation and Financing}
The European Defence Agency reports €115 billion in EU-27 equipment procurement in 2025, with collaborative procurement accounting for 24\% of equipment spending. This is below the EDA’s collective 35\% benchmark \citep{noauthor_defence_nodate,noauthor_defence_2026}. The 2026 Coordinated Annual Review on Defence also finds that national approaches remain dominant despite increasing alignment on priorities \citep{eda_card_report_2026}. Rising expenditure and substantial purchases from European industry can therefore coexist with fragmented demand.

Bruegel links fragmented demand, small orders and national preferences to weaker scale and competition \citep{wolff_governance_rearmament_2025}. Clingendael and HCSS identify early agreement on requirements, clear governance and credible long-term commitments as shared features of cooperation that has delivered durable results. They also document the limits of cooperation once national requirements diverge \citep[section~6.3]{stoelinga_catching_up_2026}. The case for joint procurement is strongest when buyers agree early enough to place compatible orders and keep meaningful competition.

Investment follows from the constraint identified. Where buyers can commit to future volumes, long-term contracts can improve order visibility. Where qualification or common standards block entry, common requirements and independent qualification can address a different barrier. Where credible orders and a viable expansion plan exist but capital remains unavailable on workable terms, financing is the relevant intervention. These are policy implications of the source evidence, with the appropriate instrument dependent on the case \citep{stoelinga_catching_up_2026,european_commission_edip_staff_working_document_2024,wolff_governance_rearmament_2025}.

\textbf{Evidence judgement.} Published expenditure figures and institutional assessments support the conclusion that coordination lags expenditure growth. The literature supports the mechanisms behind demand aggregation, but it does not establish a common cost saving or a quantified financing gap for Europe as a whole.

\section{Conclusions and Policy Implications}
First, assess Europe’s exposure at the level of the decision. Contract origin is relevant for industrial participation. Import concentration is relevant for reliance on external deliveries. Lifecycle rights and feasible substitutes determine whether an individual dependency requires action. Report each measure with its own denominator and time period.

Second, prioritise continuity and choice where switching is difficult and interruption would have serious consequences. Procurement authorities should assess maintenance and upgrade rights, access to necessary information, feasible alternative supply, and how long substitution would take. Where these conditions allow, diversified partnerships can support resilience. A higher share awarded to European manufacturers is evidence of industrial participation. Continuing control and ability to switch require their own evidence \citep{iiss_defending_europe_2026,stoelinga_catching_up_2026}.

Third, coordinate demand where joint orders can credibly reach sufficient scale. Align requirements early, make multi-year commitments where appropriate, and assess competition and access for suppliers across participating countries. Use financing where there is evidence of a capital constraint, and use procurement or qualification measures where those are the barriers \citep{stoelinga_catching_up_2026,noauthor_defence_nodate,eda_card_report_2026,wolff_governance_rearmament_2025}.

Fourth, make digital continuity and cross-border interoperability explicit procurement outcomes. Require evidence that a provider can be replaced, critical hardware remains supportable and authorised partners can use the service together. Assess shared digital suppliers and common infrastructure when judging whether alternatives are independent \citep{european_commission_cloud_ai_impact_2026,european_commission_data_act_explained,eca_chips_act_2025,european_commission_submarine_cables_2025,nato_communication_networks_strategy_2026,euspa_iris2_2026}.

The strongest conclusion is that European industrial participation and continued external dependence coexist. Europe can improve both scale and resilience by combining compatible demand and addressing specific constraints on substitution and lifecycle control. Current evidence supports that direction at policy level. It leaves individual investment decisions and the precise extent of underlying supply-chain dependence unresolved.

\section{Limitations and Use in the Intelligence Programme}
Public sources differ in contract selection, reporting period, product coverage and geography. Announced acquisitions, contract values, annual expenditure, trade values and delivery volumes cannot be added or used interchangeably. Confidential subcontracting and the conditions governing support and technology access are only partly visible. The paper’s judgements describe the strength of the available evidence for each specific conclusion. The digital evidence is drawn in part from economy-wide audits and policy documents. It establishes areas of exposure and planned responses, rather than a measured availability or switching time for defence users.

RP-001 sets out the European Defence Industrial Intelligence Programme \citep{europa_structura_fragmentation_2026}. This synthesis can serve as its public baseline. When a source updates, retain the previous observation and report whether the change reflects a new period, an expanded sample, a revision to the method or a material shift in the finding. Editorial review should focus on the comparison between sources and whether each policy conclusion follows from the evidence.

\section{Disclosure}
Prepared by Europa Structura AISBL for editorial review. The evidence derives from published research and official statistics. Policy judgements and comparisons are those of this paper. Confirm author contributions, funding and conflicts of interest before public release.

\newpage
\bibliographystyle{elsarticle-harv}
\bibliography{dsr}
\end{document}